\documentclass[conference,letterpaper]{IEEEtran}

\usepackage{amsmath,amssymb,amsthm,mathtools,mathrsfs}
\usepackage{bm}
\usepackage{microtype}
\usepackage{enumitem}
\usepackage{hyperref}

\newtheorem{theorem}{Theorem}

\newtheorem{conditions}{Conditions}

\newtheorem{definition}{Definition}
\newtheorem{example}{Example}

\newcommand{\alphabetX}{\mathcal{X}}

\newcommand{\alphabetZ}{\mathcal{Z}}

\newcommand{\alphabetU}{\mathcal{U}}

\newcommand{\As}{\mathcal{A}}
\newcommand{\Bs}{\mathcal{B}}
\newcommand{\alphabetN}{\mathcal{N}} 
\newcommand{\alphabetY}{\mathcal{Y}} 
\newcommand{\set}[1]{\mathcal{#1}}

\newcommand{\qzeron}{Q_0^{\times n}}

\usepackage{color}

\begin{document}

\title{Marton's Inner Bound for Covert Communications}
\author{%
  \IEEEauthorblockN{Yossef Steinberg}
  \IEEEauthorblockA{ 
Technion--Israel Institute of Technology\\
Haifa, Israel\\
ysteinbe@technion.ac.il}
  \and
  \IEEEauthorblockN{Mich\`ele Wigger}
  \IEEEauthorblockA{Universit\'e Paris-Saclay, CNRS, CentraleSup\'elec, L2S\\ 
                    91190 Gif-sur-Yvette, France\\
                   michele.wigger@centralesupelec.fr}
}

\maketitle

\begin{abstract}
We introduce the covert Marton inner bound for a discrete
memoryless broadcast channel with an external warden, and present a simplified expression for this bound.   In particular, we show that a certain parametrization of the auxiliary random variables $(U,V,T)$ is optimal for the evaluation of the covert Marton region.
\end{abstract}

\section{Introduction and Channel Model}

Covert communication considers communication systems in which an
external adversary, referred to as the warden, should not be able to
detect whether communication is taking place. This requirement is
typically imposed by constraining the Kullback-Leibler (KL) divergence between the
warden's output distribution induced by communication and the output
distribution induced when the transmitter sends the innocent symbol
$x_0$ at every channel use. Under standard non-redundancy conditions,
this constraint leads to the square-root law: the number of reliably
communicated information bits scales as the square root of the
blocklength. Covert capacities for point-to-point discrete memoryless
and Gaussian channels were characterized in
\cite{bash_first,bash_p2p,Bloch:16p,WangWornellZheng:16p,key}.

Covert communication over broadcast channels (BC) was studied in
\cite{bloch_journal_embedding_broadcast,ligong_broadcast,TanLee:19p}.
The works in
\cite{bloch_journal_embedding_broadcast,ligong_broadcast} considered
mixed covert/non-covert communication, whereas \cite{TanLee:19p}
considered the setting where the transmitter sends individual
messages to two receivers while the entire communication must remain
undetectable to an external warden. In this latter setting,
\cite{TanLee:19p} characterized conditions under which time-sharing
between the two receivers is optimal and established its optimality
for several important classes of broadcast channels.

More recently, the authors   \cite{SteinbergWigger:26} derived the covert capacity region of degraded BCs. It is achieved by superposition coding, and time-sharing is in general strictly suboptimal. The optimal parametrization of  the superposition coding region for covert communication assigns a nonvanishing probability to one of the cloud-center symbols $u_0$, conditioned on which all nonzero inputs have vanishing probabilities, while the remaining cloud-center values $u$ have vanishing probabilities and, conditioned on them, all inputs can have positive probabilities \cite{SteinbergWigger:26}. 

In the present work, we consider a general BC and develop a covert counterpart of Marton's region based on the one-shot Marton achievability result
of \cite{LiuCuffVerdu:15c}. We prove that an optimal parametrization of this Marton region comprises two cloud-center symbols $u_1$ and $u_2$ with nonvanishing probabilities,\footnote{Alternatively one can also phrase an optimal parametrization with a single $u_0$ of positive probability, but the two parametrizations are equivalent.} and conditioned on $u_1$ we  only have a $V$-satellite which moreover coincides with the input $X$, while conditioned on $u_2$ we only have a $T$-satellite again equal to $X$.  All other cloud-center symbols have vanishing probabilities and conditioned on them we can use an arbitrary distribution on the satellites.

\subsection{System Model and Definitions}
\begin{figure}
    \includegraphics[width=.5\textwidth]{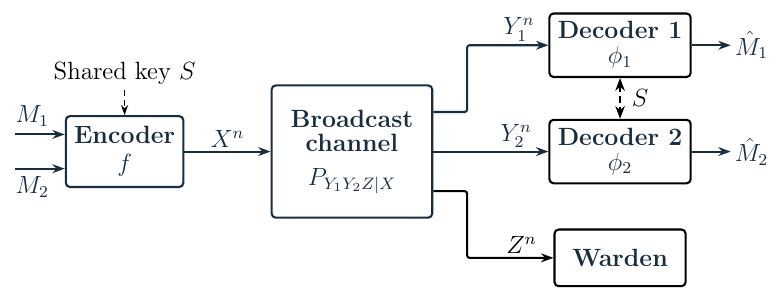}
    \caption{Two-user broadcast channel with external warden.}
    \label{fig:model_BC}
\end{figure}

Let $\alphabetX$, $\alphabetY_1$, $\alphabetY_2$, $\alphabetZ$ be finite sets. 
Denote by ${\cal P}(\alphabetX)$ the class of all distributions on $\alphabetX$.
A discrete memoryless broadcast channel (BC) with two users (see Figure~\ref{fig:model_BC}) and a warden is a quintuple
$\{\alphabetX,P_{Y_1Y_2Z|X},\alphabetY_1,\alphabetY_2,\alphabetZ\}$
where $\alphabetX$ is the input alphabet, $\alphabetY_k$ is the output alphabet of user $k$, for $k=1,2$, 
$\alphabetZ$ is the output alphabet at the warden and $P_{Y_1Y_2Z|X}$ is a transition probability matrix
from $\alphabetX$ to $\alphabetY_1\times\alphabetY_2\times\alphabetZ$. 
We denote by $P_{Z|X}$ and $P_{Y_k|X}$, for $k=1,2$, the conditional marginals of $P_{Y_1Y_2Z|X}$,
and by $P_X\circ P_{Z|X}$ the distribution on $\alphabetZ$ induced by $P_X$ at the input. 
When $P_X$ is understood from the context, we will use the notation $P_Z$, and similarly
for $P_X\circ P_{Y_k|X}$, $P_{Y_k}$ etc.
Let $x_0\in\alphabetX$ stand for the zero symbol, 
namely, the symbol fed into the channel when no communication is taking place.
Define
\begin{equation}
Q_0(z) = P_{Z|X}(z|x_0),\quad z\in\alphabetZ,
\label{eq:def_Qz}
\end{equation}
and let $Q_0$ stand for  the $n$-fold product of $Q_0$, i.e.,
\begin{equation}
Q_0^{\times n}(z^n) = \prod_{i=1}^n Q_0(z_i). \label{eq:qzeron}
\end{equation}
The goal in covert communication is to transmit information to the receivers
while keeping the distribution at the warden output close to $Q_0$.
Fix integers $\nu_k$, $k=1,2$ and transmission length $n$. 
Let $\alphabetN_k=\{1,\ldots, \nu_k\}$ stand for the set of messages of user $k$.
The transmitter and legitimate receivers share a random secret key $S$, taking values in a finite set ${\set S}$.
We assume that the key is of sufficiently large randomness, thus do not specify the size of ${\set S}$.
  \begin{definition}
 \label{def:code}
 An $(n,\nu_1,\nu_2,\epsilon,\delta)$ covert code for the BC
 $\{\alphabetX,P_{Y_1Y_2Z|X},\alphabetY_1,\alphabetY_2,\alphabetZ\}$
 with a warden consists of an encoder
 \begin{equation}
 f: \alphabetN_1\times\alphabetN_2\times{\set S} \rightarrow \alphabetX^n, \label{eq:def_enc}
 \end{equation}
 and pair of decoders
 \begin{equation}
 \phi_k: \alphabetY^n_k\times {\set S}\rightarrow \alphabetN_k,\qquad k=1,2,\label{eq:def_dec}
 \end{equation}
 such that the probabilities of error are bounded by $\epsilon$:
 \begin{IEEEeqnarray}{rCl}
 \lefteqn{
 P_{e,k} =} \nonumber\\
 &&\frac{1}{\nu_1\nu_2}\!\sum_{\substack{(m_1,m_2) \\\in \alphabetN_1\times\alphabetN_2}}\sum_{s\in{\set S}} P_S(s)
  P_{Y_k^n|X^n}\left(\set{D}_{m_k}^c(s) | f(m_1,m_2,s)\right)\leq\epsilon,\nonumber\\
 && \hspace{6.5cm}\quad k=1,2,
 \label{eq:def_pe}
 \end{IEEEeqnarray}
 and the output distribution at the warden approximates $\qzeron$ in the KL divergence sense:
 \begin{equation}
 D\left( P_{Z^n}|| Q_{0}^{\times n} \right)\leq \delta.
 \label{eq:def_divergence}
 \end{equation}
 The set $\set{D}_{m_k}(s)$ in~(\ref{eq:def_pe}) is the decoding region of message $m_k$
 \begin{equation}
 \set{D}_{m_k}(s) = \left\{y_k^n:\quad \phi_k(y_k^n,s) = m_k\right\}, \qquad k=1,2,
 \label{def:dec_region}
 \end{equation}
 and $P_{Z^n}$ in~(\ref{eq:def_divergence}) stands for the distribution of the warden output $Z^n$ induced by  the operation of  the code:
 \begin{IEEEeqnarray}{rCl}
P_{Z^n}(z^n) =
 &&  \frac{1}{\nu_1\nu_2}\sum_{\substack{(m_1,m_2) \\\in \alphabetN_1\times\alphabetN_2}}\sum_{s\in{\set S}} \frac{1}{|\mathcal{S}|}
  P_{Z^n|X^n}(z^n|f(m_1,m_2,s)). \nonumber\\\label{eq:def_pzn}
 \end{IEEEeqnarray}
 \end{definition}

In this work, we focus on BCs that satisfy the following conditions,
that are now standard in covert communications \cite{WangWornellZheng:16p,Bloch:16p,TanLee:19p}.
\begin{conditions}[Non-redundancy and absolute continuity]
\label{cond:Q0}
\begin{enumerate}[label=\alph*)]
\item The zero symbol is not redundant at the warden output. I.e., $Q_0\not\in\mbox{CH}[P_{Z|X}(\cdot|x'),\ x'\in\alphabetX\setminus\{x_0\}]$,     
         where CH stands for the convex hull.
\item Absolute continuity w.r.t. $x_0$ symbol at the warden: $P_{Z|X}(\cdot|x)\ll Q_0\quad \forall x\in\alphabetX$.
\item Absolute continuity w.r.t. $x_0$ symbol at the users' outputs: 
         $P_{Y_k|X}(\cdot|x)\ll P_{Y_k|X}(\cdot|x_0)\quad \forall x\in\alphabetX,\ \ k=1,2$.
\end{enumerate}
\end{conditions}
Part a) of Conditions~\ref{cond:Q0} guarantees that the encoder cannot mimic the no communication state
with an input distribution $P_X$ that results in the warden output distribution being equal to $Q_0$. 
If part b) is not satisfied, then there is an input symbol $x'$ that the encoder cannot use, effectively 
reducing the input alphabet size. For the single-user channel, it is shown in~\cite{Bloch:16p} that if
c) does not hold, the number of covert bits that can be transmitted
grows like $\sqrt{n}\log n$. Thus, Conditions~\ref{cond:Q0} are the most pessimistic assumptions
that still allow covert communications. For details, see~\cite[Appendix G]{Bloch:16p} and~\cite{TanLee:19p}. 

The covert rates of the code are defined as
\begin{equation}
L_k=\frac{\log \nu_k}{\sqrt{n\delta}},\quad k=1,2
\label{eq:covert_rates}
\end{equation}
\begin{definition}
A pair of covert rates $(L_1,L_2)$ is called $\delta$-achievable if for any $\epsilon>0$, $\rho>0$ and sufficiently large $n$
there exists an $(n,2^{\sqrt{n\delta}(L_1-\rho)},2^{\sqrt{n\delta}(L_2-\rho)},\epsilon,\delta)$ covert code for the BC $P_{Y_1Y_2Z|X}$.
The collection of all  $\delta$-achievable pairs is called the covert capacity region, and is denoted by ${\set L}_\delta^*$. 
\end{definition}

 \section{Main Results}

\begin{definition}
Let $\mathcal{L}^{(\mathsf{M})}_{n, \delta}$ be the set of all nonnegative pairs $(L_1,L_2)$ that for some $P_{UVT}$ over finite auxiliary alphabets $\mathcal{U}\times \mathcal{V}\times \mathcal{T}$ and some function $f\colon \mathcal{U}\times \mathcal{V}\times \mathcal{T} \to \mathcal{X}$ satisfy the following three constraints: 
\begin{subequations}
  \label{eq:covert_marton}  \begin{align}
    L_1
&\leq\sqrt{\frac{n}{\delta}}
I(U,V;Y_1),\\
L_2
&\leq\sqrt{\frac{n}{\delta}}
I(U,T;Y_2),
\\
L_1+L_2
&\leq\sqrt{\frac{n}{\delta}}
\min\!\bigl\{
I(U;Y_1),
I(U;Y_2)
\bigr\}
\nonumber \\
& \quad +
\sqrt{\frac{n}{\delta}}I(V;Y_1|U)
+
\sqrt{\frac{n}{\delta}}I(T;Y_2|U)
\nonumber \\
& \quad-
\sqrt{\frac{n}{\delta}} I(V;T|U),
\end{align}
as well as the covertness constraint:
\begin{equation}
 D\left( P_{Z}|| Q_{0} \right)\leq \frac{\delta}{n}.
\label{eq:div_constraint_limit} 
\end{equation}
\end{subequations}

\end{definition}
\begin{definition}
Define the \emph{covert Marton region}
\begin{equation}
{\mathcal L}_\delta^{(\mathsf{M})}: = \bigcap_{n\geq 1} {\mathcal L}_{n,\delta}^{(\mathsf{M})}. \label{eq:cap_intersection}
\end{equation}
\end{definition}

\begin{theorem}\label{thm:covert_marton_achievability}
For each $\delta>0$, the \emph{covert Marton region} is $\delta$-achievable:
\begin{equation}
{\mathcal L}_\delta^{(\mathsf{M})} \subseteq {\mathcal L}_\delta^{*}.
\end{equation}
\end{theorem}
In evaluating $\mathcal L_{n,\delta}^{(\mathsf M)}$, it is sufficient to restrict the auxiliary alphabets to
\begin{equation}
|\mathcal U|\leq |\mathcal X|+4,\qquad
|\mathcal V|\leq |\mathcal X|,\qquad
|\mathcal T|\leq |\mathcal X|.
\label{eq:cardinality_thm1}
\end{equation} 
This follows  from the cardinality constraints in \cite{GohariAnantharam:12}. The argument there immediately extends to the covert setup  because the cardinality constraint is proved while  preserving the $P_X$ distribution.

We next specialize the covert Marton region to a family of distributions,  where  later we prove that this family  exhausts the Marton region. 

Pick auxiliary alphabets $\mathcal{U}$, $\mathcal{V}$, $\mathcal{T}$, and  two symbols $u_1,u_2\in\mathcal U$. We then  let
\[
\Bs\triangleq\mathcal U\setminus\{u_1,u_2\}
\]
and $P_{UVT}^{\Bs}$ be an arbitrary distribution on
$\Bs\times\mathcal V\times\mathcal T$, and 
\[
f_{\Bs}:\Bs\times\mathcal V\times\mathcal T\to\mathcal X
\]
be an arbitrary deterministic mapping.

Further, we let $P_X^1$ and $P_X^2$ be two pmfs on
$\mathcal X\setminus\{x_0\}$, and choose nonnegative numbers
$\nu_0,\nu_1,\nu_2\geq0$ satisfying
\begin{equation}
\nu_0+\nu_1+\nu_2=1.
\label{eq:nu_sum}
\end{equation}
Fix arbitrary $\rho_1,\rho_2>0$ such that
$\rho_1+\rho_2=1$,
and let finally $\mu_n$ be a sequence that tends to $0$ in the order of $\sqrt{1/n}$;  the sequence is made precise in the proof of Theorem~\ref{cor:computable_marton_region}. 

We now describe the joint distribution on $(U,V,T,X)$ on which we evaluate the covert Marton region in \eqref{eq:covert_marton}
\begin{subequations}
\label{sub:parameters}
\begin{align}
P_U(u_1)
&=
\rho_1(1-\nu_0\mu_n),
\\
P_U(u_2)
&=
\rho_2(1-\nu_0\mu_n),
\\
P_U(u)
&=
\nu_0\mu_n P_U^{\Bs}(u),
\qquad u\in\Bs.
\end{align}

When $U=u_1$, we take $T$ to be constant, set $V=X$, and choose
\begin{equation}
P_{X|U}(x|u_1)
=
\begin{cases}
\displaystyle
\frac{\nu_1}{\rho_1}
\frac{\mu_n}{1-\nu_0\mu_n}P_X^1(x),
&x\neq x_0,
\\[4mm]
\displaystyle
1-
\frac{\nu_1}{\rho_1}
\frac{\mu_n}{1-\nu_0\mu_n},
&x=x_0.
\end{cases}
\label{eq:PX_u1_new}
\end{equation}
When $U=u_2$, we take $V$ to be constant, set $T=X$, and choose
\begin{equation}
P_{X|U}(x|u_2)
=
\begin{cases}
\displaystyle
\frac{\nu_2}{\rho_2}
\frac{\mu_n}{1-\nu_0\mu_n}P_X^2(x),
&x\neq x_0,
\\[2mm]
\displaystyle
1-
\frac{\nu_2}{\rho_2}
\frac{\mu_n}{1-\nu_0\mu_n},
&x=x_0.
\end{cases}
\label{eq:PX_u2_new}
\end{equation}
For $u\in\Bs$, the conditional distribution of $(V,T)$ is
$P_{VT|U=u}^{\Bs}(\cdot,\cdot)$ and
\begin{equation}
X=f_{\Bs}(u,V,T).
\end{equation}
\end{subequations}

For the above parametrization, let
$\tilde{\mathcal L}^{(\mathsf I)}$ be the set of all nonnegative pairs $(L_1,L_2)$ satisfying \begin{subequations} \begin{IEEEeqnarray}{rCl} L_1 &\leq& \sqrt{\frac{2}{\chi_2(\boldsymbol{\nu})}} \bigg[ \nu_1 \sum_{x\neq x_0} P_X^1(x) D\left( P_{Y_1|X}(\cdot|x) \middle\| P_{Y_1|X}(\cdot|x_0) \right) \nonumber \\
&& \hspace{15mm}+ \nu_0 \left[I^{\Bs}(U,V;Y_1) + D\left(
P_{Y_1}^\Bs
\middle\|
P_{Y_1|X}(\cdot|x_0)
\right)\right] \bigg], \nonumber \\\label{subeq:computable_marton_L1} \\[2mm] L_2 &\leq& \sqrt{\frac{2}{\chi_2(\boldsymbol{\nu})}} \bigg[ \nu_2 \sum_{x\neq x_0} P_X^2(x) D\left( P_{Y_2|X}(\cdot|x) \middle\| P_{Y_2|X}(\cdot|x_0) \right)\nonumber \\
&& \hspace{15mm}+ \nu_0 \left[I^{\Bs}(U,T;Y_2) + D\left(
P_{Y_2}^\Bs
\middle\|
P_{Y_2|X}(\cdot|x_0)
\right)\right] \bigg],\nonumber \\\label{subeq:computable_marton_L2} 
\end{IEEEeqnarray} 
and 
\begin{IEEEeqnarray}
{rCl}
\lefteqn{L_1+L_2 \leq  } \quad \nonumber\\ &&   \sqrt{\frac{2}{\chi_2(\boldsymbol{\nu})}} \bigg[ \nu_1 \sum_{x\neq x_0} P_X^1(x) D\left( P_{Y_1|X}(\cdot|x) \middle\| P_{Y_1|X}(\cdot|x_0) \right) \nonumber\\ &&\hspace{15mm} + \nu_2 \sum_{x\neq x_0} P_X^2(x) D\left( P_{Y_2|X}(\cdot|x) \middle\| P_{Y_2|X}(\cdot|x_0) \right) \nonumber\\ &&\hspace{15mm} + \nu_0 \min\Big\{ I^{\Bs}(U;Y_1) + D\left(
P_{Y_1}^\Bs
\middle\|
P_{Y_1|X}(\cdot|x_0)
\right), \nonumber \\&& \hspace{3cm} I^{\Bs}(U;Y_2) + D\left(
P_{Y_2}^\Bs
\middle\|
P_{Y_2|X}(\cdot|x_0)
\right)\Big\} \nonumber\\ &&\hspace{15mm} + \nu_0 I^{\Bs}(V;Y_1|U) + \nu_0 I^{\Bs}(T;Y_2|U) \nonumber\\
&&\hspace{15mm}- \nu_0 I^{\Bs}(V;T|U) \bigg]. \label{subeq:computable_marton_sum} \end{IEEEeqnarray} \end{subequations} Here all mutual information quantities carrying the superscript $\Bs$ are calculated with respect to \begin{equation}P_{UVT}^{\Bs}(u,v,t) P_{Y_1Y_2Z|X} \bigl(y_1,y_2,z|f_{\Bs}(u,v,t)\bigr). \end{equation} Moreover, \begin{equation} \chi_2(\boldsymbol{\nu}) \triangleq \chi_2\left( \nu_1P_Z^1+\nu_2P_Z^2+\nu_0P_Z^{\Bs} \middle\| Q_0 \right), \label{eq:marton_xi2} \end{equation} where \begin{align} P_Z^1(z) &\triangleq \sum_{x\neq x_0} P_X^1(x)P_{Z|X}(z|x), \\ P_Z^2(z) &\triangleq \sum_{x\neq x_0} P_X^2(x)P_{Z|X}(z|x), \\ P_Z^{\Bs}(z) &\triangleq \sum_{u\in\Bs} \sum_{u,v,t} P_{UVT}^{\Bs}(v,t|u) P_{Z|X}\bigl(z|f_{\Bs}(u,v,t)\bigr), \end{align}
 and $\chi_2(P\| Q)$ denotes the $\chi_2$-distance between $P$ and $Q$.

\begin{theorem}
\label{cor:computable_marton_region}
The region $\tilde{\mathcal{L}}^{(I)}$ is included in the covert Marton region $\mathcal L_\delta^{(\mathsf M)}$.
\end{theorem}
Using again the proof technique in \cite{GohariAnantharam:12} it can be shown that the region $\tilde{\mathcal{L}}^{(I)}$ is unchanged if the auxiliary alphabets are restricted to
\begin{equation}
|\Bs|\leq |\mathcal X|+4,\qquad
|\mathcal V|\leq |\mathcal X|,\qquad
|\mathcal T|\leq |\mathcal X|,
\label{eq:cardinality_thm2}
\end{equation}
and therefore $|\mathcal U|\leq |\mathcal X|+6$.

\begin{theorem} \label{thm:equivalence}
The covert Marton region coincides with the region $\tilde{\mathcal{L}}^{(I)}$:
\begin{equation}
\tilde{\mathcal{L}}^{(I)} = \mathcal{L}_\delta^{(\mathsf M)}, \quad \forall \delta >0.
\end{equation}
\end{theorem}

The following example evaluates Marton's region numerically and compares it to the superpositiong and time-sharing region. Notice that the channel under consideration is not degraded. 

\begin{figure}[t]
\centering
\includegraphics[width=\linewidth]
{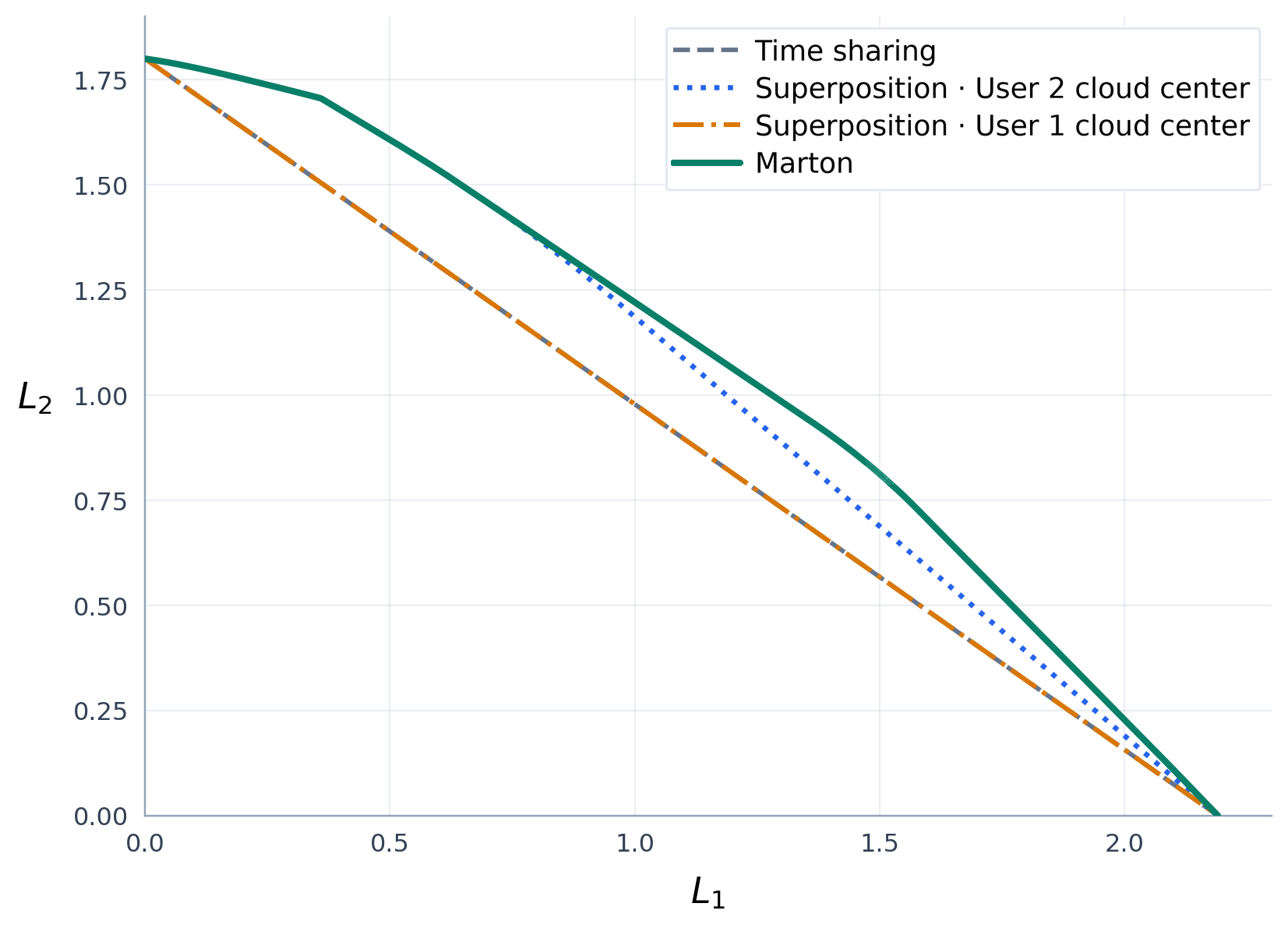}
\caption{Comparison of the achievable regions
obtained by time-sharing, superposition coding
(with either user as the cloud center), and
Marton coding.}
\label{fig:regions_example}
\end{figure}

\begin{example}
Consider a discrete memoryless broadcast channel
with input alphabet
$\mathcal{X}=\{1,2,3,4\}$ and output alphabets
$\mathcal{Y}_1=\mathcal{Y}_2=\mathcal{Z}=\{1,2,3\}$.

The channel transition matrices are
\begin{align}
P_{Y_1|X}
&=
\begin{pmatrix}
0.0764 & 0.7017 & 0.2219\\
0.3745 & 0.0098 & 0.6157\\
0.1636 & 0.2544 & 0.5820\\
0.3822 & 0.3514 & 0.2664
\end{pmatrix},
\\[1ex]
P_{Y_2|X}
&=
\begin{pmatrix}
0.2885 & 0.5280 & 0.1835\\
0.0954 & 0.1618 & 0.7428\\
0.2592 & 0.2606 & 0.4802\\
0.3031 & 0.1186 & 0.5783
\end{pmatrix},
\\[1ex]
P_{Z|X}
&=
\begin{pmatrix}
0.2767 & 0.1730 & 0.5503\\
0.0207 & 0.4858 & 0.4935\\
0.3298 & 0.4974 & 0.1728\\
0.4548 & 0.2489 & 0.2963
\end{pmatrix}.
\end{align}
Notice that the BC from $X$ to $Y_1$ and $Y_2$ is neither degraded, less noisy, nor more capable. In fact, for a uniform input $X$ over   $\{1,2\}$ the mutual information   $I(X;Y_1)=0.465383$ at Receiver 1 is larger than the mutual information  $I(X;Y_2)=0.241090$ at Receiver 2, while for a uniform input over   $\{1,4\}$  the opposite holds,  $I(X;Y_1)=(0.124591)<I(X;Y_2)=0.178675$.

Figure~\ref{fig:regions_example} shows numerical evaluations of the 
time-sharing region, the superposition coding region in \cite{SteinbergWigger:26}, and the Marton
coding region $\mathcal L_\delta^{(\mathsf M)}$. For these evaluations, we use the optimal cardinalities of the involved auxiliary random variables, as characterized in \cite{SteinbergWigger:26} for the superposition coding region and in  \eqref{eq:cardinality_thm2} for the Marton region. 
\end{example}

\section{Proof of Theorem~\ref{thm:covert_marton_achievability}}
\label{sec:covert_marton_achievability}

{
The achievability argument follows the direct part of the degraded-BC analysis \cite{SteinbergWigger:26}, and is again based on the one-shot Marton bound of \cite{LiuCuffVerdu:15c}.    
We use the following notation for the mutual information random variables~\cite{VerduHan:94p,Han:02b}:
\begin{subequations}
\label{subeq:information_rv_def}
\begin{IEEEeqnarray}{rCl}
i_{U;Y_k}(U;Y_k) &=& \log\frac{P_{Y_k|U}(Y_k|U)}{P_{Y_k}(Y_k)}\label{subeq:information_rv_def1}\\
i_{V;T|U}(V;T|U) &=& \log\frac{P_{V|U,T}(V|U,T)}{P_{V|U}(V|U)}\label{subeq:information_rv_def2}
\end{IEEEeqnarray}
\end{subequations}
and similarly for $i_{U;Y_2}(U;Y_2)$ etc.

For each $n$, take an $n$-dependent distribution $P_{UVT}^{(n)}$ and deterministic mapping $X=f_n(U,V,T)$ satisfying \eqref{eq:div_constraint_limit}, and use their $n$-fold memoryless extension $P_{U^nV^nT^nX^n}^{(n)}$. (In the following sometimes we omit the superscript ${(n)}$ for ease of readability.)}
The one-shot Marton result in \cite{LiuCuffVerdu:15c},  the assumption that $P_X$ satisfies \eqref{eq:div_constraint_limit}, and the union bound allow us to  conclude that for
 any $\tilde{\gamma}>0$ and $\ell_{1,p}, \ell_{2,p},\ell_{1,c},\ell_{2,c},r_1',r_2'\geq 0$ with $\ell_{1,p}+\ell_{1,c}=\ell_1$ and $\ell_{2,p}+\ell_{2,c}=\ell_2$, there exists an~$(n,2^{\ell_1},2^{\ell_2},\epsilon,\delta)$ covert code for the BC
if the following inequality is satisfied
\newcommand{\tgamma}{\tilde{\gamma}}
\newcommand{\sone}{\frac{1}{\sqrt{n}}}
\begin{IEEEeqnarray}{rCl}
\lefteqn{\epsilon \leq 2\exp(-\sqrt{n}\tgamma)+\exp^{-\exp(\sqrt{n}\tgamma)}}\quad \nonumber\\ 
& & + P\left[\sone i_{U^n,V^n;Y_1^n}(U^n,V^n;Y_1^n) \leq \frac{\ell_{1}+\ell_{2,c}+ r_1'}{\sqrt{n}}+ \tgamma\right] \nonumber\\
              & &    
+P\left[\sone i_{U^n,T^n;Y_2^n}(U^n,T^n;Y_2^n) \leq \frac{ \ell_{1,c}+\ell_2+r_2'}{\sqrt{n}} + \tgamma\right] \nonumber\\
& & + P\left[\sone i_{V^n;Y_1^n|U^n}(V^n;Y_1^n|U^n) \leq \frac{\ell_{1,p}+r_1'}{\sqrt{n}} + \tgamma\right]\nonumber \\ 
& & + P\left[\sone i_{T^n;Y_2^n|U^n}(T^n;Y_2^n|U^n) \leq \frac{ \ell_{2,p}+r_2' }{\sqrt{n}}+ \tgamma\right] \nonumber\\ 
& & + P\left[\sone i_{V^n;T^n|U^n}(V^n;T^n|U^n) \geq \frac{ r_1' + r_2'}{\sqrt{n}} -2\tgamma\right]  \IEEEeqnarraynumspace \label{eq:FeinsteinBC_n}
\end{IEEEeqnarray}

Following the steps in \cite{SteinbergWigger:26}, it can be shown that the random quantities $\frac{1}{\sqrt{n}}i_{U^n;Y_1^n}(U^n;Y_1^n)$ etc.  
converge in probability
to the corresponding single-letter information functions.\footnote{The analysis of the information quantities $\frac{1}{\sqrt{n}}i_{U^n;Y_k^n}(U^n;Y_k^n)$ is exactly as in \cite{SteinbergWigger:26}; for the analysis of $\frac{1}{\sqrt{n}}i_{U^n,V^n;Y_1^n}(U^n,V^n;Y_1^n)$ and $\frac{1}{\sqrt{n}}i_{U^n,T^n;Y_2^n}(U^n,T^n;Y_2^n)$  the same proof steps apply if one considers the pair $(U,T)$ as a single auxiliary.} Precisely,  
\begin{subequations}
\label{subeq:i_convergence}
\begin{IEEEeqnarray}{rCl}
 \sone i_{U^n;Y_k^n}(U^n;Y_k^n) &\longrightarrow& \sqrt{n}I(U;Y_k) \quad \mbox{in prob.}, \nonumber \\
 && \hspace{1cm} \quad k\in\{1,2\},\IEEEeqnarraynumspace
                \label{subeq:i_convergence_XY1}\\
 \sone i_{U^n,V^n;Y_1^n}(U^n,V^n;Y_1^n) &\longrightarrow&   \sqrt{n}I(U,V;Y_1) \quad  \mbox{in prob.}\nonumber \\\IEEEeqnarraynumspace 
                \label{subeq:i_convergence_UY2}\\
 \sone i_{U^n,T^n;Y_2^n}(U^n,T^n;Y_2^n) &\longrightarrow& \sqrt{n}I(U,T;Y_2) \quad \mbox{in prob.} \nonumber \\
                \label{subeq:i_convergence_XY1gU}
\end{IEEEeqnarray}
From the above limits we directly obtain the following related convergence results: 
\begin{IEEEeqnarray}{rCl}
 \sone i_{V^n;Y_1^n|U^n}(V^n;Y_1^n|U^n) &\longrightarrow& \sqrt{n}I(V;Y_1|U) \quad \mbox{in prob.} \nonumber \\
 \sone i_{T^n;Y_2^n|U^n}(T^n;Y_2^n|U^n) &\longrightarrow& \sqrt{n}I(T;Y_2|U) \quad \mbox{in prob.} \nonumber \\
\end{IEEEeqnarray}
\end{subequations}

We are left with proving the convergence of the  
 information density $\sone i_{V^n;T^n|U^n}$ (Marton binning term). We first  note that for each $n$ 
\begin{IEEEeqnarray}{rCl}
\mathbb{E}\left[\sone i_{V^n;T^n|U^n}(V^n;T^n|U^n)\right] &=& \sqrt{n}I(V;T|U).
\end{IEEEeqnarray}
We will next prove that as $n\to \infty$
\begin{IEEEeqnarray}{rCl}
\operatorname{var}\left(\sone i_{V^n;T^n|U^n}(V^n;T^n|U^n)\right) &\longrightarrow& 0,
\end{IEEEeqnarray}
which by Chebyshev's inequality then establishes the desired convergence in probability:
\begin{IEEEeqnarray}{rCl}
 \sone i_{V^n;T^n|U^n}(V^n;T^n|U^n) &\longrightarrow& \sqrt{n}I(V;T|U) \quad \mbox{in prob.} \nonumber \\
\end{IEEEeqnarray}

Indeed we have for the variance
\begin{IEEEeqnarray}{rCl}
\lefteqn{\mathsf{var}\left( \sone i_{V^n;T^n|U^n}(V^n;T^n|U^n) \right) } \quad 
\nonumber\\   &=& \frac{1}{n}\sum_{i=1}^n \mathsf{var}\left( \log\frac{P_{V|U,T}(V_i|U_i,T_i)}{P_{V|U}(V_{i}|U_i)}\right)
 \\
    &=& \mathsf{var}\left(\log\frac{P_{V|U,T}(V|U,T)}{P_{V|U}(V|U)} \right) \\
   &=& \mathsf{var}\left(i_{V;T|U}(V;T|U) \right) \\
    &\leq& \mathsf{E}\left[\left( i_{V;T|U}(V;T|U) \right)^{\!2}\ \!\right].
     \label{eq:i_UY2_conv4}\IEEEeqnarraynumspace
\end{IEEEeqnarray}

Notice next that we can restrict attention to pmfs $P_{UVT}^{(n)}$ so that $I(V;T|U)\to 0$ as $n\to \infty$ because otherwise the Marton covering term makes the achievable  region void as it dominates the remaining terms. However, when $I(V;T|U)\to 0$, then  for all tuples  $(u,v,t)$ where the limit of $P^{(n)}_{UVT}(u,v,t)$ is strictly positive, the ratio $P^{(n)}_{VT|U}(v,t|u)/(P^{(n)}_{V|U}(v|u)P^{(n)}_{T|U}(t|u))\to 1$ and both $i_{V;T|U}$ and $i^2_{V;T|U}(v;t|u)$ vanish in the limit as $n\to \infty$. The asymptotic variance is thus determined by the triples $(u,v,t)$ with vanishing $P^{(n)}_{UVT}(u,v,t)$. For these triples we have 
\begin{IEEEeqnarray}{rCl}
\lefteqn{P_{UVT}(u,v,t) i^2(V;T|U)(v;t|u)}\nonumber\\& \leq& P_{UVT}(u,v,t) \log^2 \frac{1}{P_{UVT}(u,v,t)} \to 0,
\end{IEEEeqnarray} 
where the limiting behaviour holds because $t\log^2(1/t)\to 0$ as $t\to 0$. By the finiteness of the alphabets, we  conclude that in the limit $n\to \infty$
\begin{equation}
\mathsf{var}\!\left(i_{V;T|U}(V;T|U)\right)\longrightarrow0.
\end{equation}

We have shown that for any sequence of per-symbol distributions $P^{(n)}_{UVTX}$ with  marginals $P_{X}^{(n)}$ satisfying~(\ref{eq:div_constraint_limit}), the random variables in~(\ref{eq:FeinsteinBC_n}) 
converge in probability
to the corresponding mutual information functions.
This implies that for any $\tgamma>0$ and any tuple~$\ell_{1,c}, \ell_{2,c}, \ell_{1,p}, \ell_{2,p}, r_1',r_2'\geq 0$ with $\ell_{1}=\ell_{1,c}+\ell_{1,p}$ and $\ell_{2}=\ell_{2,c}+\ell_{2,p}$ satisfying the following constraints 
\begin{subequations}
\label{subeq:f_L}
\begin{IEEEeqnarray}{rCl}
\frac{\ell_{1}+\ell_{2,c}+r_1'}{\sqrt{n\delta}} &<& \sqrt{n/\delta} I(U,V;Y_1) - \tgamma/\delta \label{subeq:f_L1}\\
\frac{\ell_{1,c}+\ell_2+r_2'}{\sqrt{n\delta}} &<& \sqrt{n/\delta} I(U,T;Y_2) - \tgamma/\delta \label{subeq:f_L2}\\
\frac{\ell_{1,p}+r_1'}{\sqrt{n\delta}} &<& \sqrt{n/\delta} I(V;Y_1|U) - \tgamma/\delta \label{subeq:f_L1}\\
\frac{\ell_{2,p}+r_2'}{\sqrt{n\delta}} &<& \sqrt{n/\delta} I(T;Y_2|U) - \tgamma/\delta \label{subeq:f_L2}\\
\frac{r_1'+r_2'
}{\sqrt{n\delta}} &>& \sqrt{n/\delta} I(V;T|U) + 2\tgamma/\delta, 
\label{subeq:f_L1L2}
\end{IEEEeqnarray}
\end{subequations}
 there exists an~$(n,\nu_1=2^{\ell_1},\nu_2=2^{\ell_2},\epsilon,\delta)$ covert code for the BC.

For $k\in\{1,2\}$ replace $\ell_{k,p}$ by $\ell_{k}-\ell_{k,c}$ and set the covert rate $L_k:=\frac{\ell_1}{\sqrt{n\delta}}$. Let then $\tgamma \to 0$  and apply a Fourier-Motzkin elimination step to get rid of the auxiliary parameters $\ell_{1,c}, \ell_{2,c}, r_1', r_2'$. This establishes the desired result in Theorem~\ref{thm:covert_marton_achievability}.

\section{Proof of Theorem~\ref{cor:computable_marton_region}}\label{sec:thm1}

For the parametrization in  \eqref{sub:parameters}, all the mutual informations occurring in $\mathcal{L}^{(M)}_{\delta}$ vanish as $\mu_n\to0$. We are thus interested in the rate of convergence, which we obtain using a Taylor expansion of all the mutual informations occurring in $\mathcal{L}^{(M)}_{\delta}$ at $\mu_n=0$. 

According to the calculations in Appendix~\ref{app:derivatives}, we obtain the following Taylor expansions
\begin{IEEEeqnarray}{rCl}
I(U;Y_1)
&=& \mu_n\nu_0 \left[
I^\Bs(U;Y_1)
+
 D\left(
P_{Y_1}^\Bs
\middle\|
P_{Y_1|X}(\cdot|x_0)
\right)\right]\nonumber \\
&&+o(\mu_n),\\
I(V;Y_1|U)&=&
\mu_n\nu_1
\sum_{x\neq x_0}P_X^1(x)
D\left(
P_{Y_1|X}(\cdot|x)
\middle\|
P_{Y_1|X}(\cdot|x_0)
\right)
\nonumber\\
&&+
\mu_n\nu_0
I^\Bs(V;Y_1|U)+o(\mu_n),\\
I(V;T|U)
&=& \mu_n\nu_0 I^{\Bs}(V;T|U)+o(\mu_n).
\end{IEEEeqnarray}
By symmetric arguments, we can also obtain: 
\begin{IEEEeqnarray}{rCl}
I(U;Y_2)
&=& \mu_n\nu_0 \left[
I^\Bs(U;Y_2)
+
 D\left(
P_{Y_2}^\Bs
\middle\|
P_{Y_2|X}(\cdot|x_0)
\right)\right]\nonumber \\
&&+o(\mu_n)
\end{IEEEeqnarray}
and 
\begin{IEEEeqnarray}{rCl}
I(T;Y_2|U)&=& 
\mu_n\nu_2
\sum_{x\neq x_0}P_X^2(x)
D\left(
P_{Y_2|X}(\cdot|x)
\middle\|
P_{Y_2|X}(\cdot|x_0)
\right)
\nonumber\\
&&+
\mu_n\nu_0
I^\Bs(V;Y_2|U)+o(\mu_n).
\end{IEEEeqnarray}

It remains to evaluate the covertness constraint. By construction,
the warden output distribution satisfies
\begin{align}
P_Z
&=
(1-\mu_n)Q_0
+
\mu_n
\left(
\nu_1P_Z^1
+
\nu_2P_Z^2
+
\nu_0P_Z^{\Bs}
\right).
\label{eq:warden_exact_mixture}
\end{align}

Therefore,
\begin{align}
D(P_Z\|Q_0)
&=
\frac{\mu_n^2}{2}
\chi_2\left(
\nu_1P_Z^1+\nu_2P_Z^2+\nu_0P_Z^{\Bs}
\middle\|
Q_0
\right)
+o(\mu_n^2)
\nonumber\\
&=
\frac{\mu_n^2}{2}
\chi_2(\boldsymbol{\nu})
+o(\mu_n^2).
\end{align}
Choosing
\begin{equation}
\mu_n
=
\sqrt{
\frac{2\delta}
{n\cdot \chi_2(\boldsymbol{\nu})}
}
\end{equation}
saturates the covertness constraint asymptotically. Since
\begin{equation}
\lim_{n\to \infty} \sqrt{\frac{n}{\delta}}\,\mu_n
=
\sqrt{\frac{2}{\chi_2(\boldsymbol{\nu})}},\label{eq:last}
\end{equation}
combining all the above considerations and letting $n\to \infty$ (and thus $\mu_n\to 0$) establishes the theorem.

\section{Proof of Theorem~\ref{thm:equivalence}}
\label{sec:marton_one_parameter}

We construct here a sufficiently general joint distribution $P_{U,V,TX}$
that adheres to~(\ref{eq:div_constraint_limit}). As a close inspection of our proof reveals, more general distributions   do not change the region since the  constraints  on $L_1$ and $L_2$ only depend on the limiting points of these more general distributions, which we exhaust in our framework. 

Let $\Bs$ be a proper subset of the auxiliary alphabet $\alphabetU$
and $\As$ its complement. Let $P_U^{\Bs}$ and  $P_U^{\As}$ be general distributions  on $\Bs$ and $\As$, respectively, and set
\begin{IEEEeqnarray}{rCl}
\hat{P}_U(u) &=& (1-\mu_n) P_U^{\As}(u) +\mu_n P_U^{\Bs}(u),  \label{subeq:structure_U}
\end{IEEEeqnarray}
where $\mu_n$ is some sequence  that tends to $0$ as $n\rightarrow\infty$ at a rate  which  will   be determined later. 

Now, fix a general mapping $f\colon \set{U}\times \set{V}\times \set{T}\to \set{X}$, and for each $u\in \Bs$ let  ${P}_{V,T|U}^{\Bs}(\cdot |u)$ be a conditional distribution on $\set{V}\times \set{T}$.  Assume also a general distribution $P^{\As}_{VT|U}(\cdot|u)$ for each $u\in \As$, 
and for each $u\in\As$,  partition the satellite alphabets as
\begin{equation}
\mathcal V=\mathcal V_0(u)\cup\mathcal V_1(u),
\qquad
\mathcal T=\mathcal T_0(u)\cup\mathcal T_1(u),
\label{eq:eqv_sat_partition}
\end{equation}
where the symbols in the subscript-$0$ sets have nonvanishing 
conditional probabilities and those in the subscript-$1$ sets have
vanishing probabilities.
As $n\to \infty$, the joint pmf $P_{UVT}$ over $\mathcal{U}\times \mathcal{V}\times \mathcal{T}$ concentrates on the set of tuples 
\begin{equation}
    \mathcal{S}_0 \triangleq\{ (u,v,t) \colon u\in \As, \ v\in \set{V}_0(u),\ t \in \set{T}_0(u)\}. 
\end{equation} 
As a consequence, the covertness constraint \eqref{eq:div_constraint_limit}, implies that the function $f$   maps every triple $(u, v, t)\in \mathcal{S}_0$ to the innocent symbol $x_0$. Moreover, 
by continuity of mutual information, the conditional mutual information $I(V;T|U)$  converges to the conditional mutual information of the pmf $P_{UVT}$ restricted to $\set{S}_0$. Since under the covertness constraint all other mutual information terms in Marton's region also tend to $0$ as $n\to \infty$, we can conclude that the constraints on $L_1$ and $L_2$ are degenerate unless the limiting distribution of $P_{VT|U}$ factorizes over  $\set{S}_0$: 
\begin{IEEEeqnarray}{rCl}
\lim_{n\to \infty} P_{VT|U=u}(v,t)&= &P^{00}_{V|U}(v|u)P^{00}_{T|U}(t|u), \nonumber\\
&&\hspace{.2cm}\quad \forall u\in \As, v\in\set{V}_0(u), t\in \set{T}_0(u), \IEEEeqnarraynumspace
\end{IEEEeqnarray} 
for some $P_{V|U}^{00}(\cdot|u)$ and $P_{T|U}^{00}(\cdot|u)$ distributions for all $u\in \As$.

We thus restrict to   distributions of the form\footnote{Here, we could consider more general distributions. A close inspection of the forthcoming proof steps however 
shows that the final result will only depend on the accumulation points of the
pmfs $P^{00}$, $P^{01}$, and $P^{10}$ and factors $\alpha_u$ and $\beta_u$.}
\begin{IEEEeqnarray}{rCl}
\lefteqn{P_{VT|U}^{\As}(v,t|u)=} \nonumber \\
&&
\begin{cases}
(1-\mu_ne_u)P_{VT|U=u}^{00}(v,t),
 &(v,t)\in\mathcal V_0(u)\times\mathcal T_0(u),\\
\mu_n\alpha_uP_{VT|U=u}^{10}(v,t),
 &(v,t)\in\mathcal V_1(u)\times\mathcal T_0(u),\\
\mu_n\beta_uP_{VT|U=u}^{01}(v,t),
 &(v,t)\in\mathcal V_0(u)\times\mathcal T_1(u),\\
\mu_n\gamma_uP_{VT|U=u}^{11}(v,t),&(v,t)\in\mathcal V_1(u)\times\mathcal T_1(u),
\end{cases}\IEEEeqnarraynumspace
\label{eq:eqv_canonical_A}
\end{IEEEeqnarray}
for some $\alpha_u,\beta_u, \gamma_u\geq0$ and $e_u:=\alpha_u+\beta_u+\gamma_u$ and conditional pmfs $P_{VT|U=u}^{01}$,  $P_{VT|U=u}^{10}$,  $P_{VT|U=u}^{11}$, and $P_{VT|U=u}^{00}=P_{V|U=u}^{00}P_{T|U=u}^{00}$.

Under this parametrization,  the mutual information terms in the covert Marton region involving  the outputs decay in the order of $\mu_n$. (This is easily checked following the calculations   in our Appendix~\ref{app:derivatives}  or  in \cite{SteinbergWigger:26}.) Hence, for the covert Marton region to be non-degenerate we need all contributions $I(V;T|U=u)$, for $u\in\As$, to be at most of order $\mu_n$. However, we observe that for pairs $(v,t)\in \mathcal V_1(u)\times\mathcal T_1(u)$ the contribution is 
 \begin{IEEEeqnarray}{rCl} 
\lefteqn{ P_{VT|U=u}(v,t) \log \frac{P_{VT|U=u}(v,t)}{P_{V|U=u}(v)P_{T|U=u}(t)}} \nonumber \\&=& \Theta\left( \mu_n \log \frac{\mu_n}{\mu_n^2}\right)= \Theta\left(\mu_n \log \frac{1}{\mu_n}\right)
 \IEEEeqnarraynumspace\end{IEEEeqnarray}which decreases to zero more slowly than $\mu_n$ and thus leads to a completely degenerate covert Marton region.  

 For  $u\in \As$, we can thus restrict without loss in optimality to distributions with zero probability over the pairs $\set{V}_1(u)\times \set{T}_1(u)$, i.e., 
 \begin{equation} \label{eq:gamma0}
 \gamma_u=0
 \end{equation} 
 in the above parametrization \eqref{eq:eqv_canonical_A}.
A consequence of this is that for $u\in\As$:
\begin{eqnarray} \label{eq:f_0}
\lefteqn{f(u,v,t)\neq x_0 }\nonumber \\ && \Rightarrow \quad (v,t)\in ( \mathcal{V}_0(u)\times \set{T}_1(u) )\cup ( \mathcal{V}_1(u)\times \set{T}_0(u)).\IEEEeqnarraynumspace 
\end{eqnarray}

We next derive the first-order behavior of the mutual information expressions in the covert Marton region for the parametrization given by \eqref{subeq:structure_U}, \eqref{eq:eqv_canonical_A}, and \eqref{eq:gamma0}, and a fully general $P_{VT|U}^{\Bs}$. Start by noting that for any $u\in \As$ and $x\neq x_0$ by \eqref{eq:f_0}:
\begin{IEEEeqnarray}{rCl}
P_{X|U}(x|u)&= &\sum_{(v,t)\colon f(u,v,t)= x} P_{VT|U=u}(v,t)
\\
&=& \Theta(\mu_n).  
\end{IEEEeqnarray}
As a consequence, for all $u\in \As$, 
\begin{IEEEeqnarray}{rCl}
\lim_{n\to \infty} 
 P_{X|U}(x|u)&=& \mathbf{1}\{x = x_0\}\\   \lim_{n\to \infty} P_{Y_k|U}(y_k|u)& = & P_{Y_k|X}(y_k|x_0), \quad k\in\{1,2\}.
\end{IEEEeqnarray}
Since also $P_{Y_k}(y_k)$ tends to $P_{Y_k|X}(y_k|x_0)$, for $k\in\{1,2\}$, we have:\begin{IEEEeqnarray}{rCl}
\lim_{n\to \infty} \log\frac{P_{Y_k|U}(y_k|u)}{P_{Y_k}(y_k)}=\lim_{n\to \infty} \log\frac{P_{Y_k|U}(y_k|u)}{P_{Y_k|X}(y_k|x_0)}=0.\label{eq:limlog1}
\IEEEeqnarraynumspace
\end{IEEEeqnarray}
As shown in Appendix~\ref{app:derivativesII}, due to \eqref{eq:limlog1} the symbols $u\in \As$ do not contribute to $I(U;Y_k)$ but only symbols $u\in \Bs$ do and
\begin{IEEEeqnarray}{rCl}
I(U;Y_k)
&=& \mu_n  \left[
I^\Bs(U;Y_k)
+
 D\left(
P_{Y_k}^\Bs
\middle\|
P_{Y_k|X}(\cdot|x_0)
\right)\right]\nonumber \\
&&+o(\mu_n).\IEEEeqnarraynumspace\label{eq:limit_U}
\end{IEEEeqnarray}

To analyze the mutual information expression $I(U,T;Y_2)$, note that for $u\in \As$ and $t\in \set{T}_0(u)$,  for any $x \in \mathcal{X}\backslash \{x_0\}$:
\begin{IEEEeqnarray}{rCl}
P_{X|T,U}(x|t,u)&=& \sum_{v \colon f(u,v,t)= x} P_{V|T,U}(v|t,u)\\ &=&\sum_{v\in \mathcal{V}_1 \colon f(u,v,t)= x} \frac{P_{VT|U=u}(v,t)
}{P_{T|U} (t|u)}\\
&=& O(\mu_n),  
\end{IEEEeqnarray} 
where the second equality holds by \eqref{eq:f_0} and the last equality  because for $t\in \set{T}_0(u)$ and  $v\in\set{V}_1(u)$ we have $P_{VT|U=u}(v,t)=\Theta(\mu_n)$ while $P_{T|U=u}(t)=\Theta(1)$. As a consequence, for $t\in\set{T}_0(u)$:
 \begin{IEEEeqnarray}{rCl}
\lim_{n\to \infty} 
 P_{X|T,U}(x|t,u)&=& \mathbf{1}\{x = x_0\}\\   \lim_{n\to \infty} P_{Y_2|T,U}(y_2|t,u)& = & P_{Y_2|X}(y_2|x_0), 
\end{IEEEeqnarray}
which implies 
\begin{IEEEeqnarray}{rCl}
\lim_{n\to \infty} \log\frac{P_{Y_2|T,U}(y_2|t,u)}{P_{Y_2}(y_2)}=\lim_{n\to \infty} \log\frac{P_{Y_2|T,U}(y_2|t,u)}{P_{Y_2|X}(y_2|x_0)}=0.
  \nonumber\\\label{eq:limlog2}
\end{IEEEeqnarray}

By contrast, for $t\in \mathcal{T}_1(u)$ we have for any $x \in \mathcal{X}\backslash \{x_0\}$:
\begin{IEEEeqnarray}{rCl}
\lefteqn{P_{X|T,U}(x|t,u)} \nonumber \\&=&\sum_{\substack{v\in \mathcal{V}_0(u) \colon\\ f(u,v,t)= x}} \frac{P_{VT|U=u}(v,t)
}{P_{T|U} (t|u)}\\
&=& \sum_{\substack{v\in \mathcal{V}_0(u) \colon \\ f(u,v,t)= x}}  \frac{ P_{VT|U=u}^{01}(v,t)}{\sum_{v'\in\set{V}_0(u)} P_{VT|U=u}^{01}(v',t) }+o(1),   \IEEEeqnarraynumspace
\end{IEEEeqnarray}
and as a consequence, defining 
\begin{IEEEeqnarray}{rCl}\lefteqn{
P^{01}_{Y_2|T,U=u}(y_2|t)}\qquad \nonumber \\&\triangleq &\sum_{v\in \set{V}_0(u)} P_{Y_2|X}(y_2|f(u,v,t)) P_{V|T,U=u}^{01}(v|t)\IEEEeqnarraynumspace\label{eq:PY2T}
\end{IEEEeqnarray} 
and 
\begin{IEEEeqnarray}{rCl}
 P_{V|T,U=u}^{01}(v|t) \triangleq \frac{ P_{VT|U=u}^{01}(v,t)}{\sum_{v'\in\set{V}_0(u)} P_{VT|U=u}^{01}(v',t) },\label{eq:PVT}
\end{IEEEeqnarray}we have for $t\in\set{T}_1(u)$:
\begin{equation} 
\lim_{n\to \infty} \log\frac{P_{Y_2|T,U}(y_2|t,u)}{P_{Y_2}(y_2)}= \lim_{n\to \infty} \log\frac{P^{01}_{Y_2|T,U=u}(y_2|t)}{P_{Y_2|X}(y_2|x_0)}.\label{eq:limlog3}
\end{equation}

As shown by the derivative calculations in Appendix~\ref{app:derivativesII}, the fact that $t$-values in $\set{T}_0(u)$ have limit zero in \eqref{eq:limlog2}, while $t$-values in $\set{T}_1(u)$ have a strictly nonzero limit in \eqref{eq:limlog3}, implies that only the $t$-values in $\mathcal{T}_1(u)$ contribute to the Taylor expansion of $I(U,T;Y_2)$ but not the $t$-values in $\set{T}_0$. More precisely, based on the derivatives obtained in  Appendix~\ref{app:derivativesII}, the following Taylor expansion holds:   
\begin{IEEEeqnarray}{rCl}
\lefteqn{I(U,T;Y_2)}\nonumber \\
&=& \mu_n  \hspace{-1mm}\sum_{\substack{u\in \As,\\ t\in \mathcal{T}_1(u)}}  \hspace{-1mm} \beta_u P_U^{\As}(u)P_{T|U=u}^{01}(t) \nonumber \\[-3.5ex]
&&\hspace{2cm}\cdot D\left( P^{01}_{Y_2|T,U=u}(\cdot| t) \| P_{Y_2|X}(\cdot|x_0)\right)
\nonumber \\ 
&&+
\nu_0 \left[
I^\Bs(U,T;Y_2)
+
 D\left(
P_{Y_2}^\Bs
\middle\|
P_{Y_2|X}(\cdot|x_0)
\right)\right]+o(\mu_n)\IEEEeqnarraynumspace\\
& \leq &  \mu_n  \hspace{-1mm}\sum_{\substack{u\in \As, x\in\mathcal{X}}}  \hspace{-1mm} \beta_u P_U^{\As}(u)P_{X|U=u}^{01}(x)\nonumber \\[-2.5ex]
&&\hspace{2cm}\cdot D\left( P^{01}_{Y_2|X}(\cdot| x) \| P_{Y_2|X}(\cdot|x_0)\right)
\nonumber \\ 
&&+
\nu_0 \left[
I^\Bs(U,T;Y_2)
+
 D\left(
P_{Y_2}^\Bs
\middle\|
P_{Y_2|X}(\cdot|x_0)
\right)\right]+o(\mu_n), \IEEEeqnarraynumspace \label{eq:UB1}
\end{IEEEeqnarray}
where the inequality holds by the convexity of KL divergence and we defined 
\begin{equation}P_{X|U=u}^{01}(x)\triangleq \sum_{\substack{v \in \set{V}_0(u), t\in \set{T}_1(u)\colon \\ f(u,v,t)=x}} P_{VT|U=u}^{01}(v,t).
\end{equation}

In the same way, we can likewise conclude that 
\begin{IEEEeqnarray}{rCl}
\lefteqn{I(U,V;Y_1)}\nonumber \\
&\leq & \mu_n \hspace{-1mm} \sum_{\substack{u\in \As,\\ x \in \mathcal{X}}} \hspace{-1mm}\alpha_u P_U^{\As}(u)P_{X|U=u}^{10}(x) D\left( P^{10}_{Y_1|X}(\cdot| x) \| P_{Y_1|X}(\cdot|x_0)\right)
\nonumber \\ 
&&+
\nu_0 \left[
I^\Bs(U,V;Y_1)
+
 D\left(
P_{Y_1}^\Bs
\middle\|
P_{Y_1|X}(\cdot|x_0)
\right)\right]\nonumber \\
&&+o(\mu_n),\IEEEeqnarraynumspace
\label{eq:UB2} \end{IEEEeqnarray}
when $P_{X|U=u}^{10}(x)$ is  defined appropriately. 

Notice next that 
by simply omitting the $\As$-contributions, we obtain
\begin{IEEEeqnarray}{rCl}
I(V;T|U)\geq \mu_n I^{\Bs}(V;T|U).\label{eq:UBM}
\end{IEEEeqnarray} 



Combine now bounds \eqref{eq:UB1}, \eqref{eq:UB2}, and \eqref{eq:UBM}, and follow the same steps as in \eqref{eq:warden_exact_mixture}--\eqref{eq:last} to account for the covertness constraint.   
Identifying in the resulting region
\begin{IEEEeqnarray}{rCl}
   \nu_1 P_X^{1}(x) &=&  \sum_{u\in\As} \alpha_u P_U^{\As}(u)P_{X|U=u}^{10}(x)\\
      \nu_2P_X^{2}(x) &=& \sum_{u\in\As}\beta_u  P_U^{\As}(u)P_{X|U=u}^{01}(x),
\end{IEEEeqnarray}
 we can conclude that the general covert Marton region $\mathcal{L}^{(M)}$ cannot be larger than the region $\tilde {\mathcal{L}}^{(I)}$. This concludes the desired proof.

\appendices

\section{Derivative Calculations}\label{app:derivatives}

We derive the first-order expansions of the mutual
information terms appearing in the covert Marton region. 
\subsection{Parametrization in \eqref{sub:parameters}}\label{app:derivativesI}

Start by analyzing the derivative
\begin{IEEEeqnarray}{rCl}
\frac{\mathrm d}{\mathrm d\mu}I(U;Y_1)
&=&
\sum_{u,y_1}
\frac{\mathrm d P_{UY_1}(u,y_1)}{\mathrm d\mu}
\log
\frac{P_{UY_1}(u,y_1)}
{P_U(u)P_{Y_1}(y_1)}
\nonumber\\
&&+
\sum_{u,y_1}
P_{UY_1}(u,y_1)
\frac{\mathrm d}{\mathrm d\mu}
\log
\frac{P_{UY_1}(u,y_1)}
{P_U(u)P_{Y_1}(y_1)}.\IEEEeqnarraynumspace
\label{eq:derivative_IUY1_1}
\end{IEEEeqnarray}
The second term in \eqref{eq:derivative_IUY1_1} can be expanded as
\begin{IEEEeqnarray}{rCl}
\lefteqn{
\sum_{u,y_1}
P_{UY_1}(u,y_1)
\frac{\mathrm d}{\mathrm d\mu}
\log
\frac{P_{UY_1}(u,y_1)}
{P_U(u)P_{Y_1}(y_1)}
}
\qquad && \nonumber\\
&=&
\sum_{u,y_1}
P_{UY_1}(u,y_1)
\frac{1}{P_{UY_1}(u,y_1)}
\frac{\mathrm d P_{UY_1}(u,y_1)}{\mathrm d\mu}
\nonumber\\
&&-
\sum_{u,y_1}
P_{UY_1}(u,y_1)
\frac{1}{P_U(u)}
\frac{\mathrm d P_U(u)}{\mathrm d\mu}
\nonumber\\
&&-
\sum_{u,y_1}
P_{UY_1}(u,y_1)
\frac{1}{P_{Y_1}(y_1)}
\frac{\mathrm d P_{Y_1}(y_1)}{\mathrm d\mu}.
\label{eq:derivative_IUY1_2}
\end{IEEEeqnarray}
The first term on the right-hand side of
\eqref{eq:derivative_IUY1_2} is
\begin{IEEEeqnarray}{rCl}
\sum_{u,y_1}
\frac{\mathrm d P_{UY_1}(u,y_1)}{\mathrm d\mu}
&=&
\frac{\mathrm d}{\mathrm d\mu}
\sum_{u,y_1}P_{UY_1}(u,y_1)
\nonumber\\
&=&
\frac{\mathrm d}{\mathrm d\mu}1
=0.
\label{eq:derivative_IUY1_3}
\end{IEEEeqnarray}
For the second term, using
$\sum_{y_1}P_{UY_1}(u,y_1)=P_U(u)$,
\begin{IEEEeqnarray}{rCl}
\lefteqn{
\sum_{u,y_1}
P_{UY_1}(u,y_1)
\frac{1}{P_U(u)}
\frac{\mathrm d P_U(u)}{\mathrm d\mu}
}
\qquad && \nonumber\\
&=&
\sum_u
\frac{\mathrm d P_U(u)}{\mathrm d\mu}
\nonumber\\
&=&
\frac{\mathrm d}{\mathrm d\mu}
\sum_uP_U(u)
=
0.
\label{eq:derivative_IUY1_4}
\end{IEEEeqnarray}
Similarly, since
$\sum_uP_{UY_1}(u,y_1)=P_{Y_1}(y_1)$,
\begin{IEEEeqnarray}{rCl}
\lefteqn{
\sum_{u,y_1}
P_{UY_1}(u,y_1)
\frac{1}{P_{Y_1}(y_1)}
\frac{\mathrm d P_{Y_1}(y_1)}{\mathrm d\mu}
}
\qquad && \nonumber\\
&=&
\sum_{y_1}
\frac{\mathrm d P_{Y_1}(y_1)}{\mathrm d\mu}
\nonumber\\
&=&
\frac{\mathrm d}{\mathrm d\mu}
\sum_{y_1}P_{Y_1}(y_1)
=
0.
\label{eq:derivative_IUY1_5}
\end{IEEEeqnarray}
It follows from
\eqref{eq:derivative_IUY1_2}--\eqref{eq:derivative_IUY1_5}
that
\begin{equation}
\sum_{u,y_1}
P_{UY_1}(u,y_1)
\frac{\mathrm d}{\mathrm d\mu}
\log
\frac{P_{UY_1}(u,y_1)}
{P_U(u)P_{Y_1}(y_1)}
=0,
\end{equation}
and thus the second summand in \eqref{eq:derivative_IUY1_1} vanishes. 

We turn attention to the first summand of \eqref{eq:derivative_IUY1_1} and  explicitly compute $\frac{\mathrm d}{\mathrm d\mu}P_{UY_1}(u,y_1)$ for the three subsets of $\mathcal{U}$. 
For $u=u_1$,
 \begin{IEEEeqnarray}{rCl} P_{UY_1}(u_1,y_1) &=&\left[ \rho_1(1-\nu_0\mu) - \nu_1\mu\right] P_{Y_1|X}(y_1|x_0) \nonumber\\ &&+ \nu_1\mu \sum_{x\neq x_0}P_X^1(x)  P_{Y_1|X}(y_1|x) , \label{eq:PUY1_u1_mu} \end{IEEEeqnarray}
and hence\begin{IEEEeqnarray}{rCl} \frac{\mathrm d}{\mathrm d\mu} P_{UY_1}(u_1,y_1) &=& -[\rho_1\nu_0 +\nu_1]P_{Y_1|X}(y_1|x_0) \nonumber\\ &&+ \nu_1 \sum_{x\neq x_0}P_X^1(x)  P_{Y_1|X}(y_1|x) . \label{eq:dPUY1_u1} \end{IEEEeqnarray} 

Similarly, for $u=u_2$, 
\begin{IEEEeqnarray}{rCl} \frac{\mathrm d}{\mathrm d\mu} P_{UY_1}(u_2,y_1) &=& -[\rho_2\nu_0 +\nu_2] P_{Y_1|X}(y_1|x_0) \nonumber\\ &&+ \nu_2 \sum_{x\neq x_0}P_X^2(x)  P_{Y_1|X}(y_1|x) . \label{eq:dPUY1_u2} \end{IEEEeqnarray} 

Finally, for $u\in\Bs$, 
\begin{equation}  \frac{\mathrm d}{\mathrm d\mu} P_{UY_1}(u,y_1) = \nu_0 P_U^\Bs(u) P_{Y_1|U}^\Bs(y_1|u), \qquad u\in\Bs. \label{eq:dPUY1_B} \end{equation} 


We next evaluate the logarithmic term
\begin{equation}
\log
\frac{P_{UY_1}(u,y_1)}
{P_U(u)P_{Y_1}(y_1)}
=
\log
\frac{P_{Y_1|U}(y_1|u)}
{P_{Y_1}(y_1)}
\end{equation}
at $\mu=0$ for the three components of $U$.

Obviously, at $\mu=0$ the  output marginal is
\begin{IEEEeqnarray}{rCl}
P_{Y_1}(y_1) |_{\mu=0}
&=&
P_{Y_1|X}(y_1|x_0).
\label{eq:PY1_mu_log}
\end{IEEEeqnarray}
The same holds also conditioned on $U=u_1$,
\begin{equation}
P_{Y_1|U}(y_1|u_1)\big|_{\mu=0}
=
P_{Y_1|X}(y_1|x_0).
\end{equation} 
from which we can conclude that 
\begin{equation}
\left. 
\log
\frac{P_{Y_1|U}(y_1|u_1)}
{P_{Y_1}(y_1)}\right|_{\mu=0} = 0.
\end{equation}
Similarly, for $u=u_2$
\begin{equation}
\left. 
\log
\frac{P_{Y_1|U}(y_1|u_2)}
{P_{Y_1}(y_1)}\right|_{\mu=0} = 0.
\end{equation}

Finally, for $u\in\Bs$, the conditional output distribution is
independent of $\mu$, and hence
\begin{equation}
\left. \log
\frac{P_{Y_1|U}(y_1|u)}
{P_{Y_1}(y_1)}\right|_{\mu=0}
=
\log
\frac{
P_{Y_1|U}^{\Bs}(y_1|u)
}{
P_{Y_1|X}(y_1|x_0)
},
\qquad u\in\Bs.
\label{eq:log_B_finite_mu}
\end{equation}

Combining all these calculations, 
 we obtain for the first summand of \eqref{eq:derivative_IUY1_1}: 
\begin{IEEEeqnarray}{rCl}
\lefteqn{\left.\frac{\mathrm d}{\mathrm d\mu} \sum_{u,y_1} P_{UY_1}^{(\mu)}(u,y_1) \log
\frac{P_{Y_1|U}(y_1|u)}
{P_{Y_1}(y_1)} \right|_{\mu=0}} \nonumber \qquad \\
&=&\nu_0\sum_{u \in \Bs, y_1\in\mathcal{Y}_1} P_{U}^{\Bs} (u) P_{Y_1|U}^{\Bs}(y_1|u) \log
\frac{
P_{Y_1|U}^{\Bs}(y_1|u)
}{
P_{Y_1|X}(y_1|x_0)
}, \nonumber \\\label{eq:dPUY1_complete} \end{IEEEeqnarray}
and for the desired derivative
\begin{IEEEeqnarray}{rCl}
\lefteqn{\left.\frac{\mathrm d}{\mathrm d\mu}I(U;Y_1)\right|_{\mu=0}}\qquad \nonumber \\
&=&
\nu_0\sum_{u \in \Bs, y_1\in\mathcal{Y}_1} P_{U}^{\Bs} (u) P_{Y_1|U}^{\Bs}(y_1|u) \log
\frac{
P_{Y_1|U}^{\Bs}(y_1|u)
}{
P_{Y_1|X}(y_1|x_0)
}\IEEEeqnarraynumspace\\[2mm]
&=& \nu_0\sum_{u \in \Bs} P_{U}^{\Bs} (u)D(P_{Y_1|U}^{\Bs}(\cdot |u) \| P_{Y_1|X}(\cdot |x_0))\IEEEeqnarraynumspace\\
&=& \nu_0 \left[
I^\Bs(U;Y_1)
+
 D\left(
P_{Y_2}^\Bs
\middle\|
P_{Y_2|X}(\cdot|x_0)
\right)\right].\label{eq:derivative_IUY1_last}
\end{IEEEeqnarray}

We next calculate the derivative of $I(V;Y_1|U)$. To this end,  write
\begin{IEEEeqnarray}{rCl}
\lefteqn{\left.\frac{\mathrm d}{\mathrm d\mu}I(V;Y_1|U)\right|_{\mu=0}}\nonumber \\
&=&\left.\rho_1\frac{\mathrm d}{\mathrm d\mu}\left[(1-\nu_0\mu)I(V;Y_1|U=u_1)\right]\right|_{\mu=0}\nonumber\\
&&+ \left.\rho_2\frac{\mathrm d}{\mathrm d\mu}\left[(1-\nu_0\mu)I(V;Y_1|U=u_2)\right]\right|_{\mu=0}\nonumber\\
&& +\nu_0 I^{\Bs}(V;Y_1|U),
\end{IEEEeqnarray}
and remark that  
\begin{equation} 
I(V;Y_1|U=u_1)=I(X;Y_1|U=u_1)
\end{equation}
and 
\begin{equation} 
I(V;Y_1|U=u_2)=0.
\end{equation}

By the standard calculations for covert communications, we then obtain: 
\begin{IEEEeqnarray}{rCl}
\lefteqn{ \rho_1 \left.  \frac{\mathrm d}{\mathrm d\mu}\left[(1-\nu_0\mu)I(X;Y_1|U=u_1)\right]\right|_{\mu=0}}  \nonumber \\
& = &  \frac{\mathrm d}{\mathrm d\mu} \sum_{x\neq x_0,y_1} \nu_1\mu P_X^1(x)P_{Y_1|X}(y_1|x)\log \frac{P_{Y_1|X}(y_1|x)}{P_{Y_1}(y_1)}\bigg|_{\mu=0} \nonumber\\
&& +   \frac{\mathrm d}{\mathrm d\mu}(\rho_1- (\rho_1\nu_0+\nu_1)\mu)P_{Y_1|X}(y_1|x_0) \nonumber \\
&& \hspace{2cm} \cdot \log \frac{P_{Y_1|X}(y_1|x_0)}{P_{Y_1}(y_1)}\bigg|_{\mu=0}
\\
&=& \nu_1 \sum_{x\neq x_0}P_X^1(x)
D\left(
P_{Y_1|X}(\cdot|x)
\middle\|
P_{Y_1|X}(\cdot|x_0)
\right),\IEEEeqnarraynumspace
\end{IEEEeqnarray}
and can conclude that
\begin{IEEEeqnarray}{rCl}
\lefteqn{
\left.
\frac{\mathrm d}{\mathrm d\mu}
I(V;Y_1|U)
\right|_{\mu=0}
}
\qquad && \nonumber\\
&=&
\nu_1
\sum_{x\neq x_0}P_X^1(x)
D\left(
P_{Y_1|X}(\cdot|x)
\middle\|
P_{Y_1|X}(\cdot|x_0)
\right)
\nonumber\\
&&+
\nu_0
I^\Bs(V;Y_1|U).
\label{eq:IUVY1_derivative_final}
\end{IEEEeqnarray}

We conclude this section with the computation of the derivative of $I(V;T|U)$ at $\mu=0$. To this end, we notice that by the degeneracy of the chosen pmf, 
\begin{equation} 
I(V;T|U=u_1)=I(V;T|U=u_2) = 0.
\end{equation}
Moreover, for any $u\in\Bs$:
\begin{equation} 
I(V;T|U=u)= \mu\nu_0 I^{\Bs}(V;T|U=u),
\end{equation}
and thus
\begin{IEEEeqnarray}{rCl}
 \left.  \frac{\mathrm d}{\mathrm d\mu}I(V;T|U)\right|_{\mu=0}
&=& \nu_0 I^{\Bs}(V;T|U).
\end{IEEEeqnarray}

\subsection{General Parametrization of Section~\ref{sec:marton_one_parameter}}\label{app:derivativesII}

Following similar steps as in the previous subsection, we can conclude that 
\begin{IEEEeqnarray}{rCl}
\frac{\mathrm d}{\mathrm d\mu}I(U;Y_1)
&=&
\sum_{u,y_1}
\frac{\mathrm d P_{UY_1}(u,y_1)}{\mathrm d\mu}
\log
\frac{P_{Y_1|U}(y_1|u)}
{P_{Y_1}(y_1)}
\nonumber\\
&&+
\sum_{u,y_1}
P_{UY_1}(u,y_1)
\frac{\mathrm d}{\mathrm d\mu}
\log
\frac{P_{Y_1|U}(y_1|u)}
{P_{Y_1}(y_1)}\IEEEeqnarraynumspace
\\
&=&\sum_{u,y_1}
\frac{\mathrm d P_{UY_1}(u,y_1)}{\mathrm d\mu}
\log
\frac{P_{Y_1|U}(y_1|u)}
{P_{Y_1}(y_1)},
\end{IEEEeqnarray}
and thus when evaluated at $\mu=0$:
\begin{IEEEeqnarray}{rCl}
\frac{\mathrm d}{\mathrm d\mu}I(U;Y_1)\bigg|_{\mu=0}
&=&
\sum_{u,y_1}
\frac{\mathrm d P_{UY_1}(u,y_1)}{\mathrm d\mu}
\log
\frac{P_{Y_1|U}(y_1|u)}
{P_{Y_1}(y_1)}\bigg|_{\mu=0}\nonumber \\\\
&\stackrel{(a)}{=}&
\sum_{u\in \Bs,y_1}
\frac{\mathrm d P_{UY_1}(u,y_1)}{\mathrm d\mu}
\log
\frac{P_{Y_1|U}(y_1|u)}
{P_{Y_1}(y_1)}\bigg|_{\mu=0}\nonumber \\\\ 
&=&
\nu_0 \left[
I^\Bs(U;Y_1)
+
 D\left(
P_{Y_2}^\Bs
\middle\|
P_{Y_2|X}(\cdot|x_0)
\right)\right],\nonumber\\
\end{IEEEeqnarray}
where in $(a)$ we used the fact that for $\mu=0$ the ratio $\frac{P_{Y_1|U}(y_1|u)}
{P_{Y_1}(y_1)}=1$ for $u\in \As$, see \eqref{eq:limlog1}. 

In a similar way, we obtain
\begin{IEEEeqnarray}{rCl}
\frac{\mathrm d}{\mathrm d\mu}I(U;Y_2)\bigg|_{\mu=0}
&=&
\nu_0 \left[
I^\Bs(U;Y_2)
+
 D\left(
P_{Y_2}^\Bs
\middle\|
P_{Y_2|X}(\cdot|x_0)
\right)\right].\nonumber\\
\end{IEEEeqnarray}

We next consider the mutual information $I(U,T;Y_2)$. Following similar steps as before, we have: 
\begin{IEEEeqnarray}{rCl}
\lefteqn{\frac{\mathrm d}{\mathrm d\mu}I(U,T;Y_2)} \nonumber \\
&=&
\sum_{u,t,y_2}
\frac{\mathrm d P_{UTY_2}(u,t,y_2)}{\mathrm d\mu}
\log
\frac{P_{Y_2|UT}(y_2|u,t)}
{P_{Y_2}(y_2)}
\nonumber\\
&&+
\sum_{u,t,y_2}
P_{UTY_2}(u,t,y_2)
\frac{\mathrm d}{\mathrm d\mu}
\log
\frac{P_{Y_2|UT}(y_2|u,t)}
{P_{Y_2}(y_2)}\IEEEeqnarraynumspace
\\
&=&\sum_{u,t,y_2}
\frac{\mathrm d P_{UTY_2}(u,t,y_2)}{\mathrm d\mu}
\log
\frac{P_{Y_2|UT}(y_2|u,t)}
{P_{Y_2}(y_2)},
\end{IEEEeqnarray}
and  when evaluated at $\mu=0$:
\begin{IEEEeqnarray}{rCl}
\lefteqn{\frac{\mathrm d}{\mathrm d\mu}I(U,T;Y_2)\bigg|_{\mu=0}}\nonumber \\
&=&
\sum_{u,t,y_2}
\frac{\mathrm d P_{UTY_2}(u,t,y_2)}{\mathrm d\mu}
\log
\frac{P_{Y_2|UT}(y_2|u,t)}
{P_{Y_2}(y_2)}\bigg|_{\mu=0}\IEEEeqnarraynumspace\\
&\stackrel{(a)}{=}&
\sum_{\substack{u\in \As, y_2,\\t\in \mathcal{T}_0(u)}}
\frac{\mathrm d P_{UTY_2}(u,t,y_2)}{\mathrm d\mu}
\log
\frac{P_{Y_2|UT}(y_2|u,t)}
{P_{Y_2}(y_2)}\bigg|_{\mu=0}\nonumber\\ 
&&+
\nu_0 \left[
I^\Bs(U,T;Y_2)
+
 D\left(
P_{Y_2}^\Bs
\middle\|
P_{Y_2|X}(\cdot|x_0)
\right)\right],\\
&\stackrel{(b)}{=}&
\sum_{\substack{u\in \As, y_2 \\t\in \mathcal{T}_0(u)}} \hspace{-.1cm}
\alpha_n P_U^{\As}(u)P_{T|U=u}^{01}(t|u) P^{01}_{Y_2|TU=u}(y_2|t)
 \nonumber \\[-2ex]
 && \hspace{3cm}\cdot\log
\frac{P_{Y_2|TU=u}^{01}(y_2|t)}
{P_{Y_2|X}(y_2|x_0)}\nonumber\\[1.2ex] 
&&+
\nu_0 \left[
I^\Bs(U,T;Y_2)
+
 D\left(
P_{Y_2}^\Bs
\middle\|
P_{Y_2|X}(\cdot|x_0)
\right)\right]\\[1.2ex]
&=&
\sum_{\substack{u\in \As, \\t\in \mathcal{T}_0(u)}} \hspace{-1mm}\alpha_n P_U^{\As}(u)P_{T|U=u}^{01}(t|u) \nonumber \\[-2ex]
&& \hspace{2cm} \cdot D( P^{01}_{Y_2|T,U=u}(\cdot| t) \| P_{Y_2|X}(\cdot|x_0))
\nonumber \\ 
&&+
\nu_0 \left[
I^\Bs(U,T;Y_2)
+
 D\left(
P_{Y_2}^\Bs
\middle\|
P_{Y_2|X}(\cdot|x_0)
\right)\right]
\end{IEEEeqnarray}
where $(a)$ holds by partitioning the $(u,t)$ values and because as explained in \eqref{eq:limlog2} for $t\in\mathcal{T}_1(u)$\begin{equation}\log\frac{P_{Y_2|UT}(y_2|u,t)}
{P_{Y_2}(y_2)}\bigg|_{\mu=0}=0;
\end{equation} and $(b)$ holds because  for $u\in \As$ and $t\in \mathcal{T}_0(u)$:
\begin{equation} 
P_{UTY_2}(u,t,y_2)= (1-\mu)P_U^{\As}(u) \mu \alpha_u  P_{T|U=u}^{01}(t)P^{01}_{Y_2|TU=u}(y_2|t), 
\end{equation}
where $P_{T|U=u}^{01}$ and $P^{01}_{Y_2|T,U=u}$ are defined in \eqref{eq:PY2T} and \eqref{eq:PVT}, and by \eqref{eq:limlog3}.

\bibliographystyle{hieeetr}
\bibliography{./references_Yossi_2025_09_16.bib}

\end{document}